\documentclass[journal]{IEEEtran}
\usepackage[utf8]{inputenc}
\usepackage[T1]{fontenc}
\usepackage{cite}
\usepackage{amsmath,amssymb,amsfonts,mathtools}
\usepackage{graphicx}
\usepackage{textcomp}
\usepackage{xcolor}
\usepackage{tikz}
\usetikzlibrary{angles,arrows.meta,calc}
\usepackage[colorlinks=true,linkcolor=blue!60!black,citecolor=green!40!black,
urlcolor=blue!60!black]{hyperref}
\graphicspath{{figures/}}
\newcommand{\nAgents}{19}
\newcommand{\gain}{2}

\newcommand{\vmax}{1}
\newcommand{\fov}{60}

\newcommand{\axisOff}{15}
\newcommand{\rmin}{0.4}
\newcommand{\rmax}{2.5}
\newcommand{\fitRot}{30}
\newcommand{\tolmm}{1}

\newcommand{\shownTime}{75}
\newcommand{\shownLo}{0.42}
\newcommand{\shownHi}{2.44}
\newcommand{\shownMargin}{2.0}

\newcommand{\snapTimes}{0, 0.5, 1, 2, 4, 8, 20}
\newcommand{\snapLast}{80}

\newtheorem{lemma}{Lemma}
\newtheorem{theorem}{Theorem}
\newtheorem{proposition}{Proposition}
\newtheorem{corollary}{Corollary}

\newenvironment{pf}{\par\noindent\textit{Proof:} }{\par}
\newcommand{\qed}{\hfill$\square$}

\newcommand{\R}{\mathbb{R}}
\newcommand{\col}{\operatorname{col}}
\newcommand{\diag}{\operatorname{diag}}
\newcommand{\X}{\mathcal{X}}

\begin{document}
\title{Planar Formation Control on Trees is Convex in Lifted Coordinates}

\author{Jes\'us Bautista Villar, Jingyi Zhao,
Nicol\'as Ryzhov Rando, and H\'ector Garc\'ia de Marina%
\thanks{This work was supported by the ERC Starting Grant iSwarm (101076091).}%
\thanks{The authors are with the Department of Computer Engineering,
Automation and Robotics, and the Institute of Mathematics of Granada,
University of Granada, Granada, Spain. Corresponding author: H\'ector
Garc\'ia de Marina (e-mail: hgdemarina@ugr.es).}%
}

\maketitle

\begin{abstract}
Gradient-based formation controllers have undesired equilibria, and the usual
remedies against collisions and sensing limits add more. We show that, for
planar formations on a tree, this is a matter of coordinates. We describe each
relative position between neighbors by the logarithm of its length and by its
angle counted with its turns. A prescribed shape, up to translations and
rotations, is then the minimum of a convex quadratic function without
constraints, and the change of coordinates is never singular. Hence its
gradient descent has no undesired equilibria, whatever the positive definite
metric with which each agent descends, and neighbors never collide. The agents
measure relative positions in local frames that only share the same
handedness and exchange one scalar per edge direction. Two families of results
follow. The metrics are roles: a leader or a failed agent
is an agent of zero weight, and agents may take turns to move. A minimum
distance, a maximum range, and a field of view between neighbors form a box
in the lifted coordinates; a convex barrier keeps the team inside it without
creating equilibria, and the turns need no memory. A simulation in local
frames illustrates the sensing limits.
\end{abstract}


\section{Introduction}
\label{sec: intro}
\IEEEPARstart{F}{ormation} controllers are typically based on
the gradient descent of a potential that penalizes deviations
from desired geometric relations between neighbors,
e.g., distances or relative positions \cite{oh2015survey}. They rarely converge
from every initial condition: distance-based controllers have undesired
equilibria at collinear and collapsed configurations
\cite{krick2009stabilisation}, and potentials that keep the agents apart or
within range add equilibria of their own, so that convergence is guaranteed, at
best, almost everywhere \cite{restrepo2023robust}.

Trees are an exception in distance-based formation control:
with a potential that is infinite when
two neighbors collide, the gradient controller attains the prescribed distances
from every initial condition in which neighbors do not coincide, and trees are
the only graphs with this property within that class of controllers
\cite{dimarogonas2010stability}. However, the distances of a tree do not define
a shape. Without a common orientation, the shape has been fixed on rigid graphs,
with global results for some of them \cite{aranda2016distributed}, or by
rebuilding a common frame: the agents align their frames if their initial
orientations lie within half a turn \cite{oh2014formation}, or estimate them
with auxiliary variables exchanged over a graph with a spanning tree, after
which the displacement-based law converges exponentially for almost all the
initial values of these variables \cite{lee2016distributed}; collisions are not
considered. Closer to this letter are the coordinates in which the constraints
do not interfere with each other: the
orthogonal variables in \cite{liu2020distance,liu2021orthogonal} and the bipolar
coordinates in \cite{mehdifar2023bipolar}, the latter being the logarithm of a
ratio of distances and an angle, give global or almost-global convergence for
directed graphs with leaders, without communication.

In this letter, we describe the relative position of two neighbors by the
logarithm of its length and by its angle counted with its turns, i.e., by its
complex logarithm. The logarithm of a distance or of a ratio is not new, as
discussed above. Our contribution is to show what the coordinates give
\emph{together} on an undirected tree: every value of them
corresponds to a formation,
the collision of two neighbors is infinitely far away, and the formation
potential is a convex quadratic function. We exploit it as follows. Firstly,
we show that a convex function of these coordinates has no critical points on
the positions other than its minimizers, whatever the positive definite
metric of each agent, and the lifted formation law follows with an
exponential rate. Secondly, we choose the metrics: the potential says where
the team goes, and the metrics say who moves. A leader, or an agent that
fails and stops, is an agent of zero weight that adds no equilibria, roles
are exchanged at any time, and agents may take turns to move. Thirdly, we show
that a minimum distance, a maximum range, and a field of view between
neighbors are intervals of the coordinates, i.e., a box. A convex barrier
keeps the team inside the box from every initial condition in it, without
undesired equilibria, and the turns need no memory. Sensing limits have been
enforced as intervals of the distance and of the bearing for vehicles that
follow a leader \cite{verginis2015decentralized,dai2021fixed}, and of the
distance for trees of rigid bodies that measure their relative orientations
\cite{verginis2019robust}, with funnels and practical convergence, and with
a switching law for three agents \cite{zhao2023triangular}. We also show how the
distance-based law on trees and
the bipolar coordinates read in the lifted coordinates; Table \ref{tab:
comparison} compares the closest approaches.

\begin{table*}[t]
\centering
\caption{Formation control on sparse graphs with measurements in local
frames.}
\label{tab: comparison}
\footnotesize
\renewcommand{\arraystretch}{1.1}
\setlength{\tabcolsep}{4pt}
\begin{tabular}{@{}p{1.95cm}p{2.55cm}p{3.15cm}p{3.05cm}p{2.75cm}p{3.15cm}@{}}
\hline
 & Distances on trees \cite{dimarogonas2010stability} & Bipolar coordinates
 \cite{mehdifar2023bipolar} & Funnels on trees \cite{verginis2019robust} &
 Virtual phases
\cite{zhao2026almost} & This letter\\
\hline
Graph & undirected tree & directed, triangulated, with
leaders & undirected tree & undirected tree & undirected tree\\
\hline
Sensing links & $2(n-1)$ & $2n-3$ & $2(n-1)$ & $2(n-1)$ & $2(n-1)$\\
\hline
Measurements & relative positions & bearings and ratios
of distances & relative positions and orientations & relative positions &
relative positions\\
\hline
Communication & none & none & none & one scalar per edge direction & one
scalar per edge direction\\
\hline
What is fixed & lengths of the edges & shape & lengths and relative
orientations & shape & shape\\
\hline
Convergence & from every start with distinct neighbors & almost
global, practical & inside the limits, practical & almost global & from every
start with distinct neighbors, exponential\\
\hline
Neighbors & never collide & never collide & never collide and
stay in range & may collide & never collide; range and field of view with a
barrier\\
\hline
Memory & none & none; funnels of time & none; funnels of
time & integrated phases & turns; none with a field of view\\
\hline
\end{tabular}
\end{table*}

The closest work is \cite{zhao2026almost}, on trees without a common
orientation, with which this letter shares the setting, the angles between
edges, and the scalars exchanged; they differ in how they treat the length of
an edge. In \cite{zhao2026almost}, the neighbor lies on a circle of the
prescribed radius, at a virtual phase that counts the turns; the law is
smooth everywhere, also where neighbors coincide, and its only undesired
equilibria are collapses of internal edges, which are saddle points, so that
its convergence is almost global, and global for stars. Here, the logarithm
of the length sends the collapse infinitely far away: the saddles disappear,
neighbors never collide, the metrics are free, and the sensing limits are
convex, at the price of high speeds and of sensitivity to noise near a
collision. Hence \cite{zhao2026almost} tolerates neighbors that come close,
and this letter keeps them apart and within the limits of their sensors.

\section{Lifted coordinates}
\label{sec: lift}
\subsection{Notation and trees}
Given a matrix $A$, we define $\overline A := A\otimes I_2$. We denote by
$\col(\cdot)$ the column vector stacking its arguments and by $\mathbf{1}$
the all-one vector. For $v = \col(v_1,\dots,v_{n-1})$ with $v_k\in\R^2$, we
define $D_v := \diag\{v_1,\dots,v_{n-1}\}\in\R^{2(n-1)\times(n-1)}$. In the
plane, $R(\phi)$ is
the rotation matrix of angle $\phi$, $E := R(\pi/2)$, and $q(\phi) :=
\col(\cos\phi,\sin\phi)$.

We consider $n\geq 3$ agents with positions $p_i\in\R^2$, stacked in
$p\in\R^{2n}$, and a tree $\mathcal{G}$ with the edges $\mathcal{E}_k$,
$k\in\{1,\dots,n-1\}$, oriented arbitrarily. Two agents are \emph{neighbors}
if they share an edge, and $\mathcal{N}_i$ is the set of the neighbors of agent
$i$. The incidence matrix $B\in\R^{n\times(n-1)}$ has the
elements $b_{ik} = +1$ $(-1)$ if $i$ is the tail (head) of $\mathcal{E}_k$,
and zero otherwise. For a tree, $B^\top B$ is positive definite
\cite{dimarogonas2010stability}; we denote by $\lambda_B$ and $\bar\lambda_B$
its smallest and largest eigenvalues. The relative positions $z :=
\overline B^\top p$ of a tree can take any value, and together with the
centroid they determine $p$. We denote by $\mathcal{D} := \{p \, : \,
z_k\neq 0 \text{ for all } k\}$ the configurations in which neighbors do not
coincide.

\subsection{The logarithm and the turns of an edge}
\begin{figure}[t]
\centering
\includegraphics[width=0.95\columnwidth]{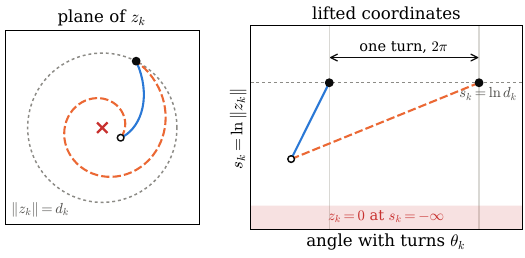}
\caption{A relative position $z_k$ (black dot) in the plane and in its lifted
coordinates. The collision (red cross) is infinitely far away, and the circle of
a prescribed distance is a horizontal line. The two segments (solid blue and
dashed orange)
end at lifted coordinates of the same $z_k$ that differ by one turn; in the
plane they are
logarithmic spirals.}
\label{fig: lift}
\end{figure}

Every $z_k\neq 0$ can be written as $z_k = e^{s_k}q(\theta_k)$ with $s_k =
\ln\|z_k\|$, where $\theta_k$ is determined up to multiples of $2\pi$. If
$z_k(t)\neq 0$ moves continuously, we choose $\theta_k(t)$ continuous as
well, so that it counts the turns of $z_k$ around the origin. We call
$x := \col(s,\theta)\in\R^{2(n-1)}$, where
$s:=\col(s_1,\dots,s_{n-1})$ and $\theta:=\col(\theta_1,\dots,\theta_{n-1})$,
the \emph{lifted coordinates} of the
formation; in the complex plane, $s_k + \mathrm{i}\theta_k$ is a logarithm of
$z_k$. Three facts are used throughout the letter. Every $x\in\R^{2(n-1)}$
corresponds to
a formation of the tree, i.e., there are no constraints; this fails if the
graph has cycles. The collision $z_k = 0$ lies infinitely far away, at
$s_k\to-\infty$. A distance is a value of $s_k$, a direction is a value of
$\theta_k$, and scaling the formation by $\rho>0$ and rotating it by $\phi$
is the translation $(s,\theta)\mapsto(s + \mathbf{1}\ln\rho, \theta +
\mathbf{1}\phi)$. The price is that $(s_k,\theta_k)$ and $(s_k,\theta_k +
2\pi)$ give the same $z_k$; see Fig. \ref{fig: lift}.

Along a differentiable $p(t)\in\mathcal{D}$, the lifted coordinates satisfy
\begin{equation}
\dot x = J(p)\,\dot p, \quad J := \begin{bmatrix} D_{\tilde z}^\top \\
D_{\tilde z^\perp}^\top \end{bmatrix}\overline B^\top, \label{eq: L}
\end{equation}
with $\tilde z_k := z_k/\|z_k\|^2$ and $\tilde z_k^\perp := E\tilde z_k$,
i.e.,
$s_k$ and $\theta_k$ change with the radial and tangential
components of $\dot z_k$, respectively.
\begin{lemma}
\label{lem: L}
For all $p\in\mathcal{D}$ and $y\in\R^{2(n-1)}$,
\begin{equation}
\frac{\lambda_B\,\|y\|^2}{\max_k\|z_k\|^2} \leq \|J^\top y\|^2 \leq
\frac{\bar\lambda_B\,\|y\|^2}{\min_k\|z_k\|^2}. \label{eq: Lbound}
\end{equation}
\end{lemma}
\begin{pf}
With $y = \col(y_s,y_\theta)$, $\|J^\top y\|^2 = \|\overline B(D_{\tilde z}y_s
+ D_{\tilde z^\perp}y_\theta)\|^2$ lies between $\lambda_B$ and
$\bar\lambda_B$ times $\sum_k(y_{s,k}^2 + y_{\theta,k}^2)/\|z_k\|^2$, because
$\tilde z_k$ and $\tilde z_k^\perp$ are orthogonal with norm $1/\|z_k\|$.
\qed\end{pf}

\subsection{A convex function has no other critical points}
Let the agents be single integrators, $\dot p_i = u_i$, and let $W$ be a
function of the lifted coordinates defined on an open convex set
$\X\subseteq\R^{2(n-1)}$. We consider the control actions
\begin{equation}
u_i = -M_i\,\nabla_{p_i}W\big(x(p)\big), \quad i\in\{1,\dots,n\},
\label{eq: law}
\end{equation}
where the angles follow the positions by continuity and $M_i\in\R^{2\times
2}$ is symmetric with $\sigma I_2\preceq M_i\preceq I_2$, $\sigma>0$. The
matrix
$M_i^{-1}$ is the metric with which agent $i$ descends; it may depend on time
and on the measurements of the agent, piecewise continuously and locally
Lipschitz, respectively. We consider the following two hypotheses
\begin{enumerate}
\item[H1)] $W$ is convex and differentiable in $\X$, and its gradient is
locally Lipschitz.
\item[H2)] $W$ is invariant under the translations of the angles $\theta$
along a subspace $\mathcal{T}$, possibly $\{0\}$, and the sublevel sets
$\X_c := \{x\in\X \, : \, W(x)\leq c\}$ are compact up to these translations.
\end{enumerate}
In words, H2 asks that $W$ grows without bound at the boundary of $\X$ and at
infinity, except along the angles that it ignores, e.g., the rotation of the
formation, for which $\mathcal{T}$ is spanned by $\mathbf{1}$. We denote
$W_{\min}:= \min W$ and $W_0 := W(x(0))$.

\begin{theorem}
\label{thm: main}
Consider the agents under (\ref{eq: law}) with H1, H2, $p(0)\in\mathcal{D}$,
and any initial angles with $x(0)\in\X$. Then:
\begin{enumerate}
\item The solution exists for all $t\geq 0$, $x(t)\in\X_{W_0}$, and the
distances between neighbors are bounded and bounded away from zero.
\item The equilibria are the configurations whose lifted coordinates
minimize $W$.
\item $W(x(t))\to W_{\min}$ as $t\to\infty$.
\item If $\|\nabla W\|^2\geq 2\kappa(W - W_{\min})$ in $\X_{W_0}$ for some
$\kappa>0$, then $W(x(t)) - W_{\min}\leq (W_0 - W_{\min})e^{-2\sigma\mu t}$ with
$\mu
:=
\kappa\lambda_B/\bar r^2$, where $\bar r$ bounds $\|z_k\|$ in $\X_{W_0}$, and
$p(t)$ converges to a point.
\end{enumerate}
\end{theorem}
\begin{pf}
From (\ref{eq: L}), $\nabla_pW = J^\top\nabla W$ and $\dot p =
-MJ^\top\nabla W$ with $M := \diag\{M_i\}$. Hence
\begin{equation}
\dot W = -\nabla W^\top JMJ^\top\nabla W\leq -\sigma\|J^\top\nabla W\|^2\leq
0.
\label{eq: Wdot}
\end{equation}
By H2, $s$ and $\nabla W$ are bounded in $\X_{W_0}$, and so is $\dot p$ by
(\ref{eq: Lbound}); thus the solution cannot leave $\X_{W_0}$ nor escape in
finite time, which is 1). By (\ref{eq: Lbound}), $J^\top$ is injective; since
$M$ is positive definite, $\dot p = 0$ if and only if $\nabla W = 0$, which
for a convex function characterizes its minimizers: this is 2). For 3),
(\ref{eq: Wdot}) and (\ref{eq: Lbound}) give $\dot W\leq
-(\sigma\lambda_B/\bar r^2)\|\nabla W\|^2$, so $\|\nabla W(x(t))\|^2$ is
integrable; it is also uniformly continuous, because $\dot x$ is bounded and
$\nabla W$ is Lipschitz in $\X_{W_0}$, by a constant $\ell_W$ that the
translations of H2 do not change. Hence, by Barbalat's lemma,
$\nabla W(x(t))\to 0$, and by
convexity $W(x) - W_{\min}\leq\|\nabla W(x)\|\,\|x - x^*\|$ for a minimizer
$x^*$, which can be chosen at a bounded distance from $x(t)$.
For 4), $\dot W\leq -2\sigma\mu(W-W_{\min})$; whenever
$W>W_{\min}$, we have
$-\frac{\mathrm{d}}{\mathrm{d}t}\sqrt{W-W_{\min}}\geq\frac{\sigma\lambda_B}{\bar
r^2}\sqrt{\frac{\kappa}{2}}\|\nabla W\|$. Integrating shows that $\|\nabla W\|$
is integrable. Since $\|\dot p\|\leq\|J^\top\nabla
W\|\leq(\sqrt{\bar\lambda_B}/\underline r)\|\nabla W\|$, where $\underline r>0$
is a lower bound on $\|z_k\|$ by 1), $\|\dot p\|$ is integrable, and hence
$p(t)$ converges to a point.
\qed\end{pf}

Theorem \ref{thm: main} is the core of the letter. Statement 2) holds because
the change of coordinates between the positions and the lifted coordinates is
never singular in $\mathcal{D}$ (Lemma \ref{lem: L}), so that it adds no
critical points to those of $W$, and a convex function has none but its
minimizers. Note that the metrics
play no role in it: they shape the transient and can be freely designed within
the stated bounds. Note also that 2) only uses that the critical points of $W$
are
its minimizers, which holds beyond convexity, e.g., under the inequality of
4) \cite{karimi2016linear}.

\section{The lifted formation law}\label{sec: tree}
\subsection{Distances and angles on a tree}
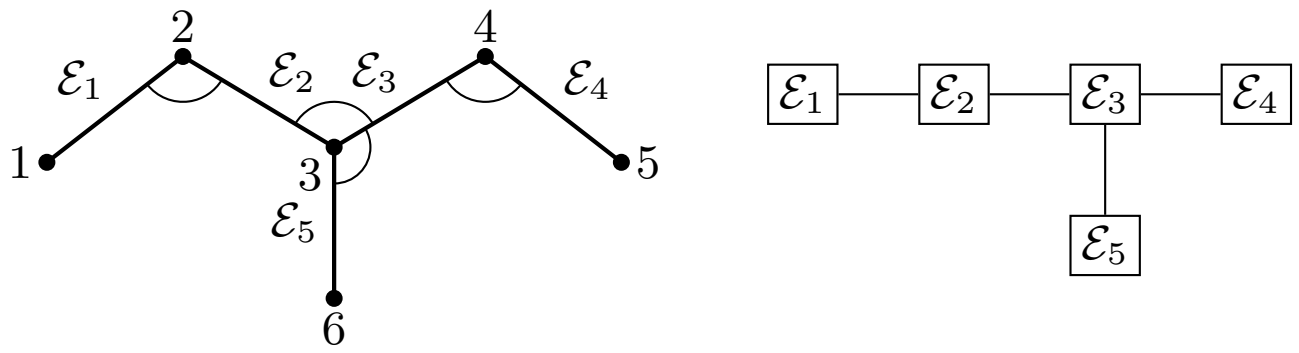
\begin{figure}[t]
\centering
\begin{tikzpicture}[>={Stealth[length=1.5mm]}]
\begin{scope}
\coordinate (v1) at (0.0,0.2);
\coordinate (v2) at (0.9,0.9);
\coordinate (v3) at (1.9,0.3);
\coordinate (v4) at (2.9,0.9);
\coordinate (v5) at (3.8,0.2);
\coordinate (v6) at (1.9,-0.7);
\pic[draw, angle radius=3mm] {angle = v1--v2--v3};
\pic[draw, angle radius=3mm] {angle = v4--v3--v2};
\pic[draw, angle radius=2.4mm] {angle = v6--v3--v4};
\pic[draw, angle radius=3mm] {angle = v3--v4--v5};
\draw[thick] (v1) -- node[above left, inner sep=1.5pt] {\small
$\mathcal{E}_1$} (v2);
\draw[thick] (v2) -- node[above right, inner sep=1.5pt] {\small
$\mathcal{E}_2$} (v3);
\draw[thick] (v3) -- node[above left, inner sep=1.5pt] {\small
$\mathcal{E}_3$} (v4);
\draw[thick] (v4) -- node[above right, inner sep=1.5pt] {\small
$\mathcal{E}_4$} (v5);
\draw[thick] (v3) -- node[left, inner sep=2.5pt] {\small $\mathcal{E}_5$} (v6);
\foreach \P in {v1,v2,v3,v4,v5,v6} \filldraw (\P) circle (1.4pt);
\node[left, inner sep=2.5pt] at (v1) {\small $1$};
\node[above, inner sep=2.5pt] at (v2) {\small $2$};
\node[below left, inner sep=2pt] at (v3) {\small $3$};
\node[above, inner sep=2.5pt] at (v4) {\small $4$};
\node[right, inner sep=2.5pt] at (v5) {\small $5$};
\node[below, inner sep=2.5pt] at (v6) {\small $6$};
\end{scope}
\begin{scope}[xshift=5.0cm, yshift=-0.05cm]
\node[draw, inner sep=2pt] (e1) at (0.0,0.7) {\small $\mathcal{E}_1$};
\node[draw, inner sep=2pt] (e2) at (1.0,0.7) {\small $\mathcal{E}_2$};
\node[draw, inner sep=2pt] (e3) at (2.0,0.7) {\small $\mathcal{E}_3$};
\node[draw, inner sep=2pt] (e4) at (3.0,0.7) {\small $\mathcal{E}_4$};
\node[draw, inner sep=2pt] (e5) at (2.0,-0.3) {\small $\mathcal{E}_5$};
\draw (e1) -- (e2) -- (e3) -- (e4);
\draw (e3) -- (e5);
\end{scope}
\end{tikzpicture}
\caption{A tree of six agents (left), with the angles of the apexes
$2$, $3$, and $4$ marked by arcs, and its angle graph (right), whose nodes
are the edges of the tree; it is again a tree.}
\label{fig: tree}
\end{figure}

Let $p^*$ be a reference configuration with $z_k^* := (\overline B^\top
p^*)_k\neq 0$. The \emph{desired shape} is $\mathcal{P}^* := \{(I_n\otimes
R(\phi))p^* + \mathbf{1}\otimes\xi \, : \, \phi\in\R, \xi\in\R^2\}$, which
does not contain the mirror image of $p^*$ unless $p^*$ is
collinear. The $n-1$ distances $d_k :=
\|z_k^*\|$ leave $n-2$ degrees of freedom of the shape free, which we fix
with angles between edges as in \cite{zhao2026almost}. We call an agent with
$|\mathcal{N}_i|\geq 2$ an \emph{apex}. It chooses $|\mathcal{N}_i|-1$ pairs of
its edges that connect all of them, and for each chosen pair $a = (k,l)$ we
define the \emph{angle} $\alpha_a := \theta_k - \theta_l$. There are
$\sum_i(|\mathcal{N}_i| - 1) = n-2$ angles, stacked as $\alpha = C^\top\theta$,
where
$C\in\R^{(n-1)\times(n-2)}$ is the incidence matrix of the \emph{angle
graph}, whose nodes are the edges of $\mathcal{G}$ and whose edges are the
angles; see Fig. \ref{fig: tree}. The angle graph is connected, because two
edges that share an agent are joined by the pairs of that agent, and it has
$n-1$ nodes and $n-2$ edges; hence it is a tree, $C^\top C$ is positive
definite with smallest eigenvalue $\lambda_C$, and $\ker C^\top$ is spanned by
$\mathbf{1}$, i.e., the angles ignore the rotation of the formation and
nothing else. Consequently, with $s^* := \col(\ln d_k)$ and $\alpha^* :=
C^\top\theta^*$ for any angles $\theta^*$ of $z^*$, we have that
$p\in\mathcal{P}^*$ if $s = s^*$ and $\alpha = \alpha^*$.

\subsection{The law and its convergence}
We define the errors $e := s - s^*$ and $\epsilon := \alpha -
\alpha^*$, i.e., $e_k = \ln(\|z_k\|/d_k)$, and the formation potential
\begin{equation}
V := \frac{k_s}{2}\|e\|^2 + \frac{k_\theta}{2}\|\epsilon\|^2, \quad
k_s,k_\theta>0, \label{eq: V}
\end{equation}
which is a convex quadratic function of the lifted coordinates. With $W = V$,
(\ref{eq: law}) and (\ref{eq: L}) give the \emph{lifted law}
\begin{equation}
u_i = -M_i\sum_{k=1}^{n-1}b_{ik}\big(k_se_k\,I_2 + k_\theta\gamma_k\,E\big)
\frac{z_k}{\|z_k\|^2}, \quad \gamma := C\epsilon, \label{eq: control}
\end{equation}
where each edge contributes a term along the edge, which corrects its length,
and a term across it, which turns its two agents around each other. Let $V_0
:= V(x(0))$, $\bar e := \sqrt{2V_0/k_s}$, and
\begin{equation}
\mu := \frac{\lambda_B\min\{k_s,\lambda_Ck_\theta\}}{\big(\exp(\bar e)
\max_kd_k\big)^2}. \label{eq: mu}
\end{equation}

\begin{corollary}\label{cor: tree}
Consider the agents under (\ref{eq: control}) with $p(0)\in\mathcal{D}$ and
any initial angles. Then the equilibria belong to $\mathcal{P}^*$,
$d_k\exp(-\bar e)\leq\|z_k(t)\|\leq d_k\exp(\bar e)$ for all $t\geq 0$ and all
the edges, $V(t)\leq V_0e^{-2\sigma\mu t}$, and $p(t)$ converges to a point of
$\mathcal{P}^*$.
\end{corollary}
\begin{pf}
The potential (\ref{eq: V}) satisfies H1 with $\X = \R^{2(n-1)}$, and H2
with $\mathcal{T} = \ker C^\top$, since it is invariant under
translations of $\theta$ along $\mathcal{T}$ and its sublevel sets bound $s$
and
$\alpha$. Since $k_s
e_k^2\leq 2V\leq 2V_0$, we have the bounds on $\|z_k\|$ and $\bar r =
\exp(\bar e)\max_kd_k$.
Finally, $\nabla V = \col(k_se, k_\theta C\epsilon)$ gives $\|\nabla V\|^2\geq
k_s^2\|e\|^2 + \lambda_Ck_\theta^2\|\epsilon\|^2\geq
2\min\{k_s,\lambda_Ck_\theta\}V$, and Theorem \ref{thm: main} applies with
$W_{\min} = 0$.
\qed\end{pf}

The bounds are explicit but conservative; close to the desired shape the
errors decay at the rate of the linearization.
Note that (\ref{eq: control}) commands high
speeds between close neighbors. A speed limit $v_{\max}>0$, i.e., the action
$u_i\min\{1, v_{\max}/\|u_i\|\}$, handles them: it is the particular metric
$M_i = \sigma_iI_2$, whose lower bound $\sigma$ follows from the bounds on
$\|z_k\|$.

\subsection{Local frames, communication, and the turns}\label{sec: local}
Agent $i$ measures the relative positions of its neighbors in its own frame,
which is rotated by an unknown constant angle $\vartheta_i$; all the frames
have the same handedness. Hence it knows ${}^iz_k := R(\vartheta_i)^\top z_k$
for its edges. The error $e_k$ does not depend on the frame. An apex follows
the angles with turns ${}^i\theta_k = \theta_k - \vartheta_i$ of its
measurements and computes the errors $\epsilon_a$ of its own angles, in which
$\vartheta_i$ cancels. The term $\gamma_k = \gamma_k^i + \gamma_k^j$ splits
into the angles of the two agents of the edge, which exchange these two
scalars. Then agent $i$ applies (\ref{eq: control}) with ${}^iz_k$ instead of
$z_k$, which is $R(\vartheta_i)^\top u_i$ because rotations of the plane
commute, with $M_i$ written in its own frame. At the start, each apex counts
the turns of each of its angles so that it is within half a turn of its
target, i.e., $|\epsilon_a|\leq\pi$. No apex needs to agree with the others:
since $C^\top$ has full rank, any angles chosen this way are $C^\top\theta$
for some angles $\theta$ of the edges.

The turns are a memory, and the statements above hold for the positions
together with the turns. In the terminology of attitude
control, the lifted law is
a feedback designed on a covering space \cite{bhat2000topological}, paired
with a mechanism with memory that lifts the measured path
\cite{mayhew2013path}. Hence the same positions with different turns
produce different motions, and a formation at the desired shape whose angles
are remembered with wrong turns leaves it to undo them, i.e., it exhibits
\emph{unwinding}; we do not claim the global asymptotic stability of
$\mathcal{P}^*$ as a set of positions, which no continuous feedback achieves
\cite{bhat2000topological}. Section \ref{sec: limits} shows a case without
memory.

\subsection{Two published laws in the lifted coordinates}
\label{sec: related}
\emph{Distances on trees.} The potential in \cite{dimarogonas2010stability}
for an edge is $(\|z_k\|^2 - d_k^2)^2/\|z_k\|^2 = 2d_k^2(\cosh(2e_k) - 1)$,
i.e., a convex function of the lifted coordinates that ignores the angles.
Its convergence on trees then follows from Theorem \ref{thm:
main} with $M_i = I_2$
and $\mathcal{T}= \R^{n-1}$,
and (\ref{eq: V}) is its quadratic form completed with the angular half of
\cite{zhao2026almost}.

\emph{Bipolar coordinates.} In \cite{mehdifar2023bipolar}, a follower $i$
with the neighbors $j$ and $j'$ controls the logarithm of the ratio of its two
distances and the angle between its two edges. With the edges $(i,j)$ and
$(i,j')$, they are $s_{ij} - s_{ij'}$ and $\theta_{ij} - \theta_{ij'}$, i.e.,
differences of lifted coordinates, and one checks from (21)--(24) in
\cite{mehdifar2023bipolar} that its control action is $u_i =
-h_i\nabla_{p_i}W_i$, where $W_i$ is half the sum of the squares of its two
transformed errors and $h_i>0$ is the scale factor of the bipolar
coordinates: a gradient in a metric of the follower. Two differences explain
the results. The performance funnel keeps the angle within one turn, and, apart
from
collocated agents, the excluded initial conditions are those on the cut. And
each follower descends
its own function while its neighbors do not react, which removes the
communication and the mismatches between the two ends of an edge, but is not
the descent of one function, so that Theorem \ref{thm: main} does not apply
and the analysis is a cascade.

\subsection{Disturbances, and the choice of $W$ and of the metrics}
\label{sec: disturbances}
Consider velocity disturbances, $\dot p = u + \nu(t)$. By (\ref{eq: L}),
they act on $V$ only through $\overline B^\top\nu$, i.e., through the
differences between neighbors: a wind that is the same for all the agents
moves the formation without deforming it. The lifted law is only locally
input-to-state stable \cite{sontag2008input}: small differences leave $V$
bounded, ending of the order of their square, and neighbors apart, and the
allowed size grows as the initial errors shrink, up to a ceiling. Larger
differences can separate two neighbors, because the quadratic potential pulls
them with a force $k_se_k/\|z_k\|$ that decays when they are far.

This comes from choosing $W$ quadratic for brevity, not from Theorem
\ref{thm: main}, which leaves $W$ and the metrics free. The potential
$2d_k^2(\cosh 2e_k - 1)$ of \cite{dimarogonas2010stability} (Section
\ref{sec: related}) is also convex in $e_k$, only steeper: its force grows
linearly with $\|z_k\|$ when the neighbors are far and as $1/\|z_k\|^3$ when
they are close. With the same angular terms, Theorem \ref{thm: main} applies,
and no bounded disturbance separates neighbors; the price is speeds that grow
with the errors, which a speed limit caps. The metrics may also depend on the
errors. If every agent moves at its speed limit along its descent direction,
$V$ does not increase while the disturbances of all the agents fit in a disc
of radius smaller than $v_{\max}$, since a common part does not count, and
the errors vanish in finite time, although this metric is discontinuous at
the shape. Larger differences may outrun any law under the speed limit, e.g.,
two neighbors pushed apart faster than $2v_{\max}$; others, such as a
rotation of the team, do not deform the shape.

\section{Who moves: metrics as roles}
\label{sec: roles}
The potential (\ref{eq: V}) decides where the team goes; the metrics, which
Theorem \ref{thm: main} leaves free, decide how, and we read them as roles. Let
$M_i = w_iI_2$, where $w_i$ is a \emph{weight}. Agents with different
weights, e.g., with different costs of moving, should still form the
shape. A
\emph{leader}, or an agent that fails and stops, has $w_i = 0$, which Theorem
\ref{thm: main} does not cover; the others should form the shape around it
without detecting anything. And agents may \emph{take turns} to move, with
$w_i\in\{0,1\}$, e.g., while the others serve as beacons.

\begin{proposition}
\label{pro: roles}
Consider the lifted law (\ref{eq: control}) with $M_i = w_i(t)I_2$,
$w_i(t)\in[0,1]$, and $p(0)\in\mathcal{D}$. The bounds on $\|z_k\|$ of
Corollary \ref{cor: tree} hold, and the following statements
hold:
\begin{enumerate}
\item If the weights are constant and positive, then $\sum_ip_i/w_i$ is
constant and $\sum_ip_i^\top E\,\dot p_i/w_i = 0$.
\item If $w_j = 0$ for one agent and $w_i\geq\sigma>0$ for the others, then
$V(t)\leq V_0e^{-2\sigma\mu t/n}$ and $p(t)$ converges to a point of
$\mathcal{P}^*$.
\item If $w_i(t)\in\{0,1\}$ and every agent has $w_i = 1$ for a total duration
of at least $\tau$ in every interval $[t, t + T]$, then $V(t_0 + T)\leq(1 -
\eta)V(t_0)$
for all $t_0\geq 0$, with $\eta := \tau\mu/(1 + n\ell^2\tau T)$, where $\ell$
bounds the norm of the Hessian of $V$ with respect to $p$
where $V\leq V_0$.
\end{enumerate}
\end{proposition}
\begin{pf}
Let $g_i := \nabla_{p_i}V$, so that $\dot V = -\sum_iw_i\|g_i\|^2\leq 0$ and
the bounds follow as in Corollary \ref{cor: tree}. Since $V$ is invariant
under translations and rotations of the formation, $\sum_ig_i = 0$ and
$\sum_ip_i^\top Eg_i = 0$, which is 1) because $\dot p_i/w_i = -g_i$. For 2),
$g_j = -\sum_{i\neq j}g_i$ gives $\|g_j\|^2\leq(n-1)\sum_{i\neq j}\|g_i\|^2$,
i.e., $\|\nabla_pV\|^2\leq n\sum_{i\neq j}\|g_i\|^2$; hence $\dot V\leq
-(\sigma/n)\|\nabla_pV\|^2\leq -(2\sigma\mu/n)V$ by (\ref{eq: Lbound}) and the
proof of Corollary \ref{cor: tree}, and in particular the others are at rest
only if $g_j = 0$ as well. For 3), let $\Delta := V(t_0) - V(t_0 + T)$. In
the interval, $\int\|\dot p\|\leq\sqrt{T\int\|\dot p\|^2} = \sqrt{T\Delta}$,
and the solution stays where $V\leq V_0$, so that $\|g_i(t) -
g_i(t_0)\|\leq\ell\sqrt{T\Delta}$ and $\|g_i(t)\|^2\geq\|g_i(t_0)\|^2/2 -
\ell^2T\Delta$. Integrating over a total duration of $\tau$
within the times in which each agent moves,
$\Delta\geq\sum_i\tau\Big(\tfrac{1}{2}\|g_i(t_0)\|^2 - \ell^2T\Delta\Big) =
\tfrac{\tau}{2}\|\nabla_pV(t_0)\|^2 - n\tau\ell^2T\Delta$,
and $\|\nabla_pV\|^2\geq 2\mu V$ gives the result.
\qed\end{pf}

Statement 1) says that the descent is orthogonal, in the metric of the weights,
to the motions that
the potential ignores: the weights do not change the shape, but they decide
where the formation ends and with which orientation, and agents with small
weights travel less. In 2), the leader adds no equilibria, and since $V$ does
not increase
for any weights, the role can be handed over at any time. Two agents that do
not move fix their relative position, a constraint like that
of a cycle, and the
shape is not reached in general. Statement 3) is the descent
of one block of coordinates at a time, whose linear rate follows from
$\|\nabla_pV\|^2\geq 2\mu V$ as for randomized and greedy coordinate descent
\cite{karimi2016linear}, here for any
order; turns that tend to zero cost a factor $n$ in the rate, the price of
sharing the time.

\begin{figure*}[t]
\centering
\includegraphics[width=\textwidth]{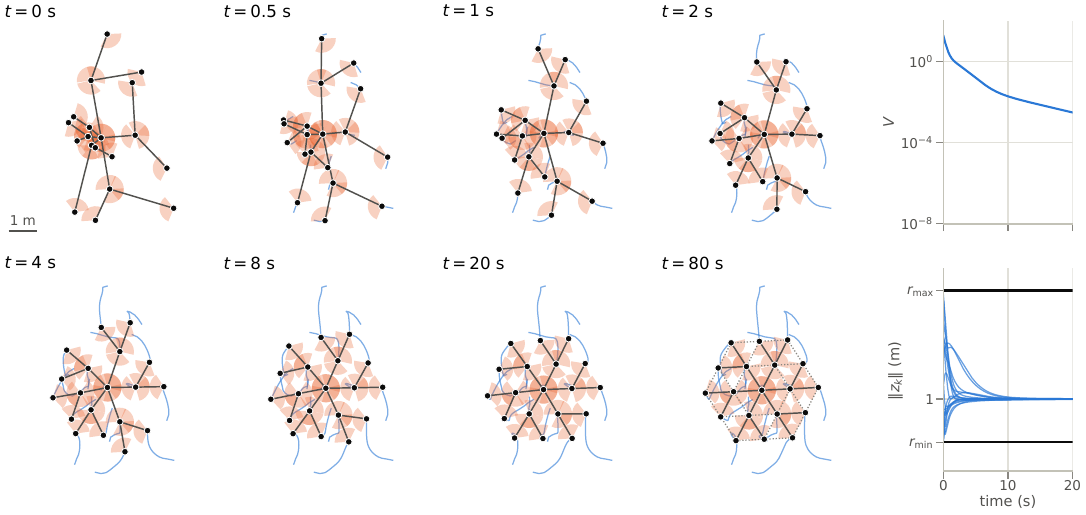}
\caption{The run of Section \ref{sec: sim}: snapshots of the $\nAgents$
agents (dots) at $t = \snapTimes$, and $\snapLast$\,s, with the tree
(solid), the trails, and the field of view of each agent toward each neighbor
(sectors); at $\snapLast$\,s, the other links of the lattice are dotted. Every
edge stays inside the sectors of its two agents. Right: the potential, and
the length of every edge, which stays between the range limits (solid).}
\label{fig: results}
\end{figure*}

\section{Sensing limits between neighbors are a box}
\label{sec: limits}
Let the sensors impose a minimum distance $r_{\min}$, e.g., the size of the
agents, and a maximum range $r_{\max}$, with $r_{\min}<d_k<r_{\max}$.
Moreover, agent $i$ sees the neighbor of its edge $\mathcal{E}_k$ only if its
bearing is within $\varphi<\pi/2$ of the axis of a sensor fixed in the frame
of the agent. In the plane these constraints are an annulus cut by sectors.
In the lifted coordinates they are intervals: $s_k\in(\ln r_{\min},\ln
r_{\max})$, and $\theta_k$ in the intersection of the two intervals of the
two agents of the edge, which is a single interval since two arcs shorter
than half a turn meet in at most one arc. Therefore the admissible set is a box
$\X$, which is convex.
For each interval $(\underline y,\bar y)$ let $\beta(\cdot)$ be a convex
\emph{barrier} that vanishes in $[\underline y+\delta,\bar y-\delta]$ and
grows without bound at $\underline y$ and $\bar y$, with a locally Lipschitz
derivative, and let
\begin{equation}
W := V + \sum_k\beta_k^s(s_k) + \sum_{k}\sum_{i\in\mathcal{E}_k}
\beta_{ik}^\theta({}^i\theta_k). \label{eq: Wb}
\end{equation}
The law (\ref{eq: law}) for (\ref{eq: Wb}) is (\ref{eq: control}) with $k_s
e_k + \beta_k^{s\prime}(s_k)$ instead of $k_se_k$, and with the derivative
$\beta_{ik}^{\theta\prime}({}^i\theta_k)/k_\theta$ added by agent $i$ to the
scalar $\gamma_k^i$ that it sends.

\begin{proposition}
\label{pro: limits}
Consider the agents under (\ref{eq: law}) with (\ref{eq: Wb}) and $x(0)$ in
the box $\X$. Then:
\begin{enumerate}
\item The sensing limits hold for all $t\geq 0$, the equilibria are the
minimizers of $W$, and $W(x(t))\to\min_\X W$.
\item If a rotation of the desired shape lies in the box shrunk by $\delta$,
then $V(x(t))\to 0$, i.e., $p(t)$ converges to $\mathcal{P}^*$; the rate is
that of Corollary \ref{cor: tree} if $x(t)$ stays in the shrunk box from some
time on.
\item ${}^i\theta_k$ is a function of the bearing that agent $i$ measures;
hence the law is a static feedback of the measurements, without turns to
remember.
\end{enumerate}
\end{proposition}
\begin{pf}
The function (\ref{eq: Wb}) is convex in the box and grows without bound at
its faces, and its sublevel sets are compact since every $\theta_k$ is
bounded; thus H1 and H2 hold with $\mathcal{T} = \{0\}$, and 1)
follows from Theorem
\ref{thm: main}. For 2), $W = 0$ at the lifted coordinates of that rotation,
so $\min_\X W = 0$ and $V\leq W\to 0$; in the shrunk box, $\nabla W = \nabla
V$. The solution may approach an end of the window of rotations below with
the barriers active, so no rate is given in general. For 3), the interval of
$\theta_k$ is shorter than a turn, so that ${}^i\theta_k$ is
the angle of the
sensor axis plus the measured offset of the bearing.
\qed\end{pf}

Proposition \ref{pro: limits} keeps neighbors apart, connected, and visible
without creating equilibria, because the three limits are convex in the
lifted coordinates and so is their barrier, whereas a barrier in the plane
adds critical points \cite{restrepo2023robust}. If the desired shape does not
fit in the limits, the team converges to the minimizers of $W$, a compromise
inside them. Statement 3) complements Section \ref{sec: local}: the memory of
the turns is needed because the punctured plane of an edge has a hole, and a
field of view narrower than a turn removes the hole. The targets
$\alpha_a^*$ are then taken on the sheet of the sensors, which each apex
knows. Range limits alone need no additional communication, and with them
$\mathcal{T}$ is again spanned by $\mathbf{1}$. The field of view is what needs
the angles, and it also confines the
rotation of the formation, which $V$ ignores, to a window: the rotations that
keep every neighbor inside its sector.

\section{Numerical validation}
\label{sec: sim}
We consider $n = \nAgents$ agents whose desired shape is a regular hexagonal
lattice of side $1$\,m: a center, a ring of six, and a ring of twelve. The
tree joins the center with the inner ring, and every agent of the inner ring
with two of the outer one; at each apex, the angles are those between
adjacent edges, and $k_s = k_\theta = \gain$. Every agent has the same range
limits, $r_{\min} = \rmin$\,m and $r_{\max} = \rmax$\,m, and one sensor of
half-angle $\varphi = \fov^\circ$ per neighbor, whose axis is within
$\axisOff^\circ$ of the bearing of the neighbor in the desired shape.
Hence the sectors are compatible with the shape: every rotation of it by at
most $\fitRot^\circ$ lies in the box shrunk by the barriers, as statement 2)
of Proposition \ref{pro: limits} asks. The agents cannot check this
condition; without it, the team ends at a compromise inside the limits, by
statement 1). The barriers act within $15^\circ$ of either
angular boundary of each sector and within $0.25$ of either endpoint of each
interval of $s_k$,
the angles are computed
from the bearings without memory, and the
speed limit is $\vmax$\,m/s, which is enforced through the
metric. We integrate the law (\ref{eq:
law}) for (\ref{eq: Wb}) in continuous time, in frames with
random orientations and with the scalars of each edge as in Section
\ref{sec: local}.

Fig. \ref{fig: results} shows a run that starts inside the limits. The edges
stay between $\shownLo$ and $\shownHi$\,m, close to both range limits, every
neighbor stays at least $\shownMargin^\circ$ inside its field of view, and
the agents reach the shape in $\shownTime$\,s, to a shape error of
$\tolmm$\,mm.

\section{Conclusions}
\label{sec: conc}
Planar formation control on a tree is a convex problem in the logarithm of
the lengths of its edges and their angles counted with turns, and the roles
of the agents and the sensing limits between neighbors can be
incorporated into this framework without introducing undesired equilibria.
Theorem \ref{thm: main} asks only for a convex function
of these coordinates, so that other objectives and constraints that are
convex in them can be added in the same way.
Graphs with cycles, whose
constraints are not convex, are ongoing work.

\bibliographystyle{IEEEtran}
\bibliography{references}

\begin{thebibliography}{10}
\providecommand{\url}[1]{#1}
\csname url@samestyle\endcsname
\providecommand{\newblock}{\relax}
\providecommand{\bibinfo}[2]{#2}
\providecommand{\BIBentrySTDinterwordspacing}{\spaceskip=0pt\relax}
\providecommand{\BIBentryALTinterwordstretchfactor}{4}
\providecommand{\BIBentryALTinterwordspacing}{\spaceskip=\fontdimen2\font plus
\BIBentryALTinterwordstretchfactor\fontdimen3\font minus
  \fontdimen4\font\relax}
\providecommand{\BIBforeignlanguage}[2]{{%
\expandafter\ifx\csname l@#1\endcsname\relax
\typeout{** WARNING: IEEEtran.bst: No hyphenation pattern has been}%
\typeout{** loaded for the language `#1'. Using the pattern for}%
\typeout{** the default language instead.}%
\else
\language=\csname l@#1\endcsname
\fi
#2}}
\providecommand{\BIBdecl}{\relax}
\BIBdecl

\bibitem{oh2015survey}
K.~Oh, M.~Park, and H.~Ahn, ``A survey of multi-agent formation control,''
  \emph{Automatica}, vol.~53, pp. 424--440, 2015.

\bibitem{krick2009stabilisation}
L.~Krick, M.~Broucke, and B.~Francis, ``Stabilisation of infinitesimally rigid
  formations of multi-robot networks,'' \emph{International Journal of
  Control}, vol.~82, no.~3, pp. 423--439, 2009.

\bibitem{restrepo2023robust}
E.~Restrepo, A.~Lor{\'i}a, I.~Sarras, and J.~Marzat, ``Robust consensus of
  high-order systems under output constraints: Application to rendezvous of
  underactuated {UAV}s,'' \emph{IEEE Transactions on Automatic Control},
  vol.~68, no.~1, pp. 329--342, 2023.

\bibitem{dimarogonas2010stability}
D.~Dimarogonas and K.~Johansson, ``Stability analysis for multi-agent systems
  using the incidence matrix: Quantized communication and formation control,''
  \emph{Automatica}, vol.~46, no.~4, pp. 695--700, 2010.

\bibitem{aranda2016distributed}
M.~Aranda, G.~L{\'o}pez-Nicol{\'a}s, C.~Sag{\"u}{\'e}s, and M.~Zavlanos,
  ``Distributed formation stabilization using relative position measurements in
  local coordinates,'' \emph{IEEE Transactions on Automatic Control}, vol.~61,
  no.~12, pp. 3925--3935, 2016.

\bibitem{oh2014formation}
K.~Oh and H.~Ahn, ``Formation control and network localization via orientation
  alignment,'' \emph{IEEE Transactions on Automatic Control}, vol.~59, no.~2,
  pp. 540--545, 2014.

\bibitem{lee2016distributed}
B.~Lee and H.~Ahn, ``Distributed formation control via global orientation
  estimation,'' \emph{Automatica}, vol.~73, pp. 125--129, 2016.

\bibitem{liu2020distance}
T.~Liu, M.~de~Queiroz, and F.~Sahebsara, ``Distance-based planar formation
  control using orthogonal variables,'' in \emph{Proc. IEEE Conference on
  Control Technology and Applications}, 2020, pp. 64--69.

\bibitem{liu2021orthogonal}
T.~Liu and M.~de~Queiroz, ``An orthogonal basis approach to formation shape
  control,'' \emph{Automatica}, vol. 129, p. 109619, 2021.

\bibitem{mehdifar2023bipolar}
F.~Mehdifar, C.~Bechlioulis, J.~Hendrickx, and D.~Dimarogonas, ``{2-D} directed
  formation control based on bipolar coordinates,'' \emph{IEEE Transactions on
  Automatic Control}, vol.~68, no.~7, pp. 4175--4190, 2023.

\bibitem{verginis2015decentralized}
C.~Verginis, C.~Bechlioulis, D.~Dimarogonas, and K.~Kyriakopoulos,
  ``Decentralized {2-D} control of vehicular platoons under limited visual
  feedback,'' in \emph{Proc. IEEE/RSJ International Conference on Intelligent
  Robots and Systems}, 2015, pp. 3566--3571.

\bibitem{dai2021fixed}
S.~Dai, K.~Lu, and X.~Jin, ``Fixed-time formation control of unicycle-type
  mobile robots with visibility and performance constraints,'' \emph{IEEE
  Transactions on Industrial Electronics}, vol.~68, no.~12, pp.
  12\,615--12\,625, 2021.

\bibitem{verginis2019robust}
C.~Verginis, A.~Nikou, and D.~Dimarogonas, ``Robust formation control in
  {SE(3)} for tree-graph structures with prescribed transient and steady state
  performance,'' \emph{Automatica}, vol. 103, pp. 538--548, 2019.

\bibitem{zhao2023triangular}
X.~Zhao, Q.~Yang, Y.~Pan, and H.~Fang, ``Triangular formation control with
  mixed distance and bearing measurements under limited field of view
  constraints,'' \emph{International Journal of Robust and Nonlinear Control},
  vol.~33, no.~12, pp. 7374--7391, 2023.

\bibitem{zhao2026almost}
J.~Zhao, Y.~Wu, and H.~G. de~Marina, ``Almost-global planar formation control
  on any connected graph without a common orientation,'' 2026, submitted to
  IEEE Transactions on Automatic Control, arXiv:2611.27595.

\bibitem{karimi2016linear}
H.~Karimi, J.~Nutini, and M.~Schmidt, ``Linear convergence of gradient and
  proximal-gradient methods under the {P}olyak-{{\L}}ojasiewicz condition,'' in
  \emph{Machine Learning and Knowledge Discovery in Databases (ECML PKDD
  2016)}.\hskip 1em plus 0.5em minus 0.4em\relax Springer, 2016, pp. 795--811.

\bibitem{bhat2000topological}
S.~Bhat and D.~Bernstein, ``A topological obstruction to continuous global
  stabilization of rotational motion and the unwinding phenomenon,''
  \emph{Systems \& Control Letters}, vol.~39, no.~1, pp. 63--70, 2000.

\bibitem{mayhew2013path}
C.~Mayhew, R.~Sanfelice, and A.~Teel, ``On path-lifting mechanisms and
  unwinding in quaternion-based attitude control,'' \emph{IEEE Transactions on
  Automatic Control}, vol.~58, no.~5, pp. 1179--1191, 2013.

\bibitem{sontag2008input}
E.~Sontag, ``Input to state stability: Basic concepts and results,'' in
  \emph{Nonlinear and Optimal Control Theory}, ser. Lecture Notes in
  Mathematics, P.~Nistri and G.~Stefani, Eds.\hskip 1em plus 0.5em minus
  0.4em\relax Berlin: Springer, 2008, vol. 1932, pp. 163--220.

\end{thebibliography}

\end{document}